\documentclass[unnumsec,webpdf,modern,large]{oup-authoring-template}%

\usepackage{etoolbox}
\makeatletter
\def\societylogo{}%
\providecommand{\@journaltitle}{}
\patchcmd{\ps@opening}{\color{black!20}\rule{45pt}{55pt}}{}{}{}
\patchcmd{\ps@opening}{\color{black!20}\rule[-7.5pt]{55pt}{20pt}}{}{}{}
\patchcmd{\ps@opening}{\color{black!20}\rule{55pt}{20pt}}{}{}{}
\patchcmd{\ps@opening}{,\ \@copyrightyear}{\relax}{}{}
\patchcmd{\ps@opening}{, \@copyrightyear}{\relax}{}{}
\patchcmd{\ps@opening}{,  \thepage--\thelastpage}{\relax}{}{}
\patchcmd{\ps@opening}{, \thepage--\thelastpage}{\relax}{}{}
\patchcmd{\ps@opening}{\fontsize{6.25bp}{8bp}\selectfont\@history\par\raggedright}{\relax}{}{}
\patchcmd{\ps@opening}{\fontsize{6.25bp}{8bp}\selectfont\@history\par\raggedright}{\relax}{}{}
\patchcmd{\ps@opening}{\fontseries{m}\selectfont$\copyright$ The Author(s) \@pubyear. Copyright and licence statements to be updated by the publisher during production.}{\relax}{}{}
\patchcmd{\ps@opening}{\fontseries{m}\selectfont$\copyright$ The Author(s) \@pubyear. Copyright and licence statements to be updated by the publisher during production.}{\relax}{}{}
\makeatother

\begin{document}
\pagestyle{plain}
\firstpage{1}


\title[Skill-rating relationship of players in competitive games]{How opponent selection shapes the skill–rating relationship of players in competitive games}

\author[1,2]{Shatadru Saha}
\author[3]{Shivani Choudhury}
\author[4]{Vishwa Bandhu Pathak}
\author[4,$\ast$]{Deepak Bhat\ORCID{0000-0001-9387-4951}}

\address[1]{School of Physical Sciences, National Institute of Science Education and Research, Jatni 752050, India}
\address[2]{Homi Bhabha National Institute, Training School Complex, Anushaktinagar, Mumbai 400094, India}
\address[3]{Department of Physics and Astronomy, University of New Mexico, USA}
\address[4]{Department of Physics, School of Advanced Sciences, Vellore Institute of Technology, Vellore 632014, Tamil Nadu, India}

\corresp[$\ast$]{To whom correspondence should be addressed: \href{email:deepak.bhat@vit.ac.in}{deepak.bhat@vit.ac.in}}

\received{Date}{0}{Year}
\revised{Date}{0}{Year}
\accepted{Date}{0}{Year}


\abstract{Player ratings are widely regarded as indicators of their intrinsic skill in competitive games. However, how strategic opponent selection, whereby players choose their opponents based on their ratings, influences the skill-rating relationship remains poorly understood. We investigate the relationship between chess players' ratings and their playing accuracy using an agent-based model in which accuracy is treated as the probability of a player making engine-like moves throughout a game.  We find that random pairing of players produces a definite relationship between skill and rating, but the resulting ratings are an order of magnitude lower than those observed in real-world chess players. In contrast, strategic pairing, in which players select opponents with ratings similar to their own in a regulated manner, can reproduce the range of ratings observed in competitive chess. Strikingly, we find that personalized strategic pairing —a common practice in chess—can undermine the relationship between skill and rating, allowing a player with lower intrinsic skill to attain a higher rating than a more skilled player.} 

\keywords {Competitive games, Chess rating, Elo rating, Opponent selection}


\otherabstract[Significance statement]{When does a performance-based rating system cease to measure the underlying skill it is intended to quantify? We often assume that a highly rated player is more skilled than low-rated players. However, ratings are determined not only by game outcomes, which reflect the players' skills, but also by how players select their opponents. Tactical opponent selection can lead to an inflated rating, whereas an oblivious choice can result in an artificial decline. Our investigation of {\it in silico} competitive games reveals how opponent selection helps players to calibrate their ratings and its implications for the relationship between skill and rating. It also unveils that individualized opponent selection can weaken the skill–rating relationship, thereby compromising the reliability of ratings as measures of intrinsic skill.}

\maketitle

\section{Introduction}
Games have been an integral part of human society since ancient times. Whether pursued for competition, leisure, or both, they have long been an engaging human activity. Beyond entertainment, games serve as a medium for social interaction and cognitive development, fostering cooperation, competition, and strategic thinking. They also provide structured settings in which interactions between individuals produce observable outcomes, typically classified as victory, draw, or defeat \cite{Luce1959}. 

Although the outcome of a game between two players is often uncertain, players' skills play a crucial role \cite{Scarf2022,Jerdee2024}. Skills are neither unique nor easily quantifiable, but ratings assigned to players serve as indicators of their skill levels. In high-level competitive games, specific rating systems, such as Elo or Glicko, are commonly adopted to assign numerical ratings to players \cite{Langville2012,Glickman2025}. According to the update rules of these rating systems, a player's rating is revised after each game based on the game outcome and the opponent's rating. A victory increases the player's rating, whereas a defeat decreases it. Consequently, a player's rating is expected to reflect their playing skill \cite{Chowdhary2023}. However, in competitive games, players can influence the pool of opponents they face by choosing specific tournaments or competitions \cite{Julien2022,HallLiu2024}. Such opponent selection can serve as a strategy for improving one's rating, while an inappropriate choice of opponents may have the opposite effect. Despite its potential influence, how opponent selection shapes the relationship between a player's skill and rating has received little attention. 

Chess, a strategic game that originated in India \cite{murray1913history}, is one of the most widely played games worldwide and has captivated individuals from diverse fields, including the arts, sciences, and sports \cite{fine2015players}. Identifying skill in chess is relatively less difficult. Empirical analyses of chess games show that the accuracy, which measures the proximity of a player's moves to engine-like best moves, can be regarded as a measure of playing skill \cite{bilalic2026,chacoma2025emergent}. Players who play more accurately are also generally known to attain higher ratings \cite{bilalic2026,chacoma2025emergent,blanch2023age,Regan2012,Adhikari2024}. Furthermore, chess players selectively choose their opponents by participating in specific tournaments permitted by FIDE \cite{FIDEHandbook}. These aspects make chess a suitable setting for investigating how opponent selection influences the relationship between skill and rating. 

\begin{figure*}
\centering
\includegraphics[width=0.99\linewidth]{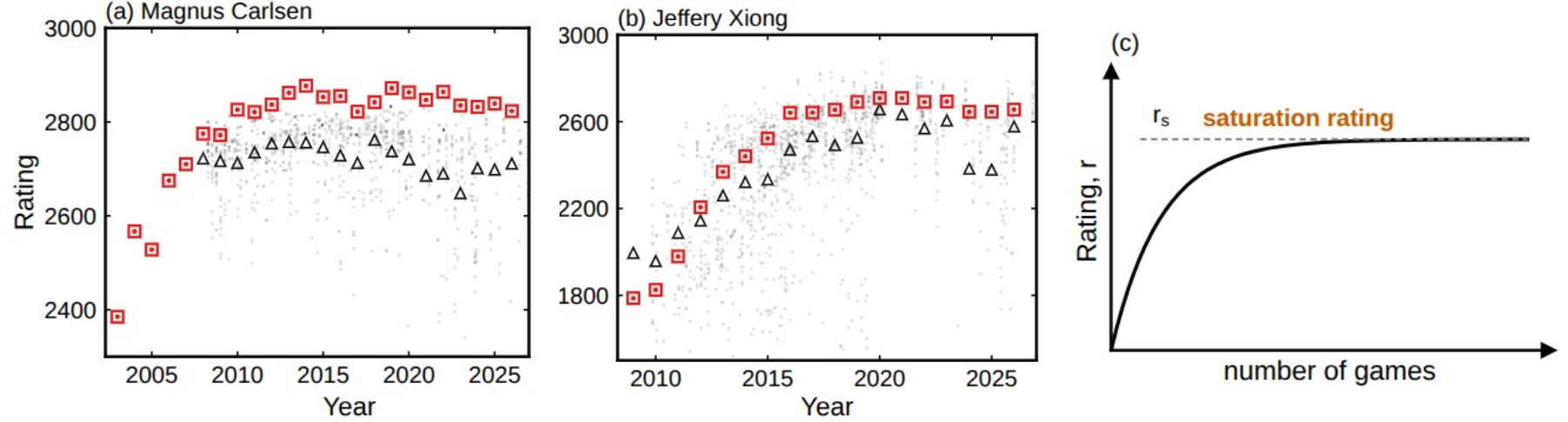}
\caption{Rating (red squares) of top chess players, (a) Magnus Carlsen and (b) Jeffery Xiong, at different years, as reported by FIDE \cite{fide_top_players_open_2026} in July. The gray dots in the background represent the ratings of the opponents, and the black triangles indicate the average ratings of the opponents the players faced. Being the highest-rated player, Magnus Carlsen predominantly faced opponents with considerably lower ratings. In contrast, Jeffery Xiong faced opponents with ratings both higher and lower than his own. More data is available in SI (Fig.~S1). (c) Schematic illustration of the rating evolution of a top-rated player as a function of the number of games. }
\label{fig:fig1}
\end{figure*}

In chess, the Elo rating system is widely used to assign numerical ratings to players \cite{elo1978rating, Glickman2025}. Extensive historical data on chess ratings, spanning nearly two decades, are publicly available through the website of the International Chess Federation (FIDE) \cite{fide_top_players_open_2026}. These data also reveal that new players enter the list with an average rating of about 1400, well above the rating floor of 1000 (increased to 1400 in March 2024) \cite{FIDEHandbook}. For top players, the rating then increases with participation in games and tends to approach a saturation value, $r_s$. For elite chess players, this saturation rating is around 2700, with the highest rating ever achieved being 2882 \cite{fide_top_players_open_2026}. Typical rating growth of two top-rated chess players and the range of ratings of their opponents are shown in Figure~\ref{fig:fig1}(a) and (b). The figures also show that the players play with opponents of similar rating. Figure~\ref{fig:fig1}(c) depicts a schematic growth of a chess player's rating with the number of games.

For the Elo rating system to provide a reliable measure of playing strength in chess, the saturation rating should reflect a player's intrinsic skill and consistently distinguish between players of different skill levels: a player with higher intrinsic skill should attain a higher saturation rating \cite{Glickman2025}. However, a recent analysis of historical chess ratings revealed that incumbent World Champions were not the highest-rated players in the world for approximately 43\% of the time they held the title \cite{Nathaniel2022}. More than five players have occupied the number-one position in the world rankings for over a year without ever becoming undisputed World Champions \cite{Nathaniel2022}. This discrepancy is also evident in the distribution of peak ratings. Of the 19 undisputed World Champions in chess history, 15 have held an official FIDE rating, and only five of them have crossed the 2800 rating threshold as of December 2026 \cite{FIDE2026,OlimpBase}. In contrast, 15 players have achieved a classical FIDE rating above 2800, ten of whom have never been undisputed World Champions \cite{FIDE2026}. While these observations demand the study of Elo rating dynamics of chess players, a few earlier studies have examined the chess-rating systems using theoretical and computational approaches \cite{Vaziri2018,Daniel2013,During2019,jabin2015,David2017,Hamilton2025,Roberto2026}. However, these studies primarily focus on the convergence of Elo ratings to steady-state values \cite{During2019,jabin2015}, the predictive power of rating systems \cite{Daniel2013,Vaziri2018}, and rating discrepancies arising from intransitivity \cite{Hamilton2025}. A theoretical framework that connects a player's intrinsic skill to game outcomes and, in turn, to rating updates, thereby predicting the evolution of player ratings, remains elusive. Moreover, a detailed investigation of the effect of opponent selection on the rating is yet to be carried out.

In this study, we investigate the evolution of Elo ratings in chess using an agent-based model that explicitly incorporates skill-dependent game outcomes and outcome-dependent rating updates. We establish a relationship between skill and rating under random pairing of players. However, the ratings attained under random pairing are an order of magnitude lower than those observed among real-world chess players. We show that strategic opponent selection plays a crucial role in reproducing real-world rating distributions. In this strategy, each player selects a fraction of the total player pool consisting of opponents with the closest ratings to boost their own rating. Furthermore, through specific examples, we demonstrate that unregulated opponent selection, in which players are free to choose their opponents, can undermine the relationship between skill and rating, allowing a less-skilled player to attain a higher rating than a more-skilled player.

\section{Rating dynamics under random pairing}
\begin{figure*}
\centering
\includegraphics[width=0.9\linewidth]{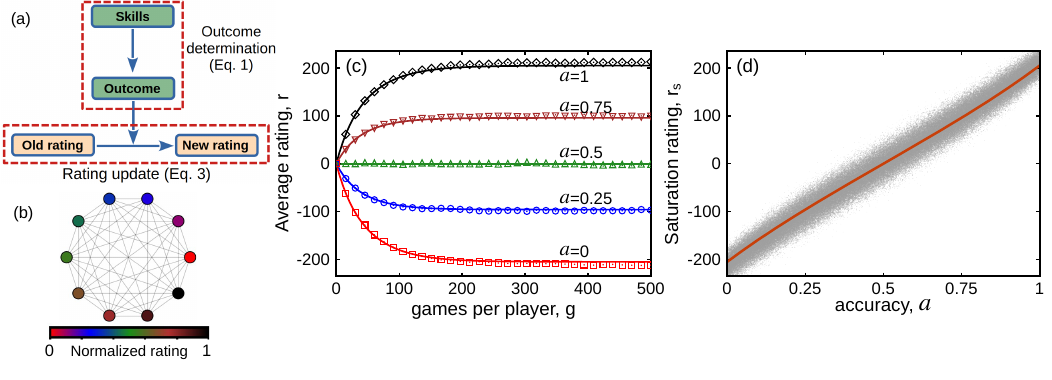}
\caption{Model for rating evolution of chess players with random pairing in games: (a) Games between two players result in an outcome that depends on the skill of the players. The rating of the two players is updated using the outcome according to the Elo rating scheme. (b) Random pairing, in which every player can be paired with any other player, corresponds to a complete interaction network.  (c) Average rating of players with different accuracy (averaged over 1000 trajectories). Symbols are Monte Carlo simulation results, and the solid line is from numerical integration of Eq.~\ref{eq:ratingupdate2}. (d) Saturation rating increases with the accuracy of the players. Gray background represents the rating of individual players after reaching saturation, and the solid line is the average saturation rating given in Eq.~\ref{eq:eq7}. The spread of the gray dots indicates the standard deviations of the rating fluctuations.}
\label{fig:fig2}
\end{figure*}

We consider a population of \(N\) players, each characterized by two attributes: playing accuracy (\(a\)) and rating (\(r\)).  Let \(\{a_1,a_2,\ldots,a_N\}\) and \(\{r_1,r_2,\ldots,r_N\}\) denote the sets of accuracies and ratings, respectively, of the \(N\) players. We assume that accuracy ($a$) represents an intrinsic skill that remains unchanged throughout a player's games. For simplicity, the accuracy of each player is drawn independently from a uniform distribution over the interval \([0,1]\). In contrast, the rating (\(r\)) is used to infer a player's accuracy from the outcomes of the games they play. We initialize the rating of every player to zero, and let it evolve as the player participates in games. 

In each game, two players are selected randomly from the population of \(N\) players to compete against each other. We refer to this selection procedure as \emph{random pairing}. See Fig.~\ref{fig:fig2}(b) for the interaction network between the players. We assume that the outcome of a game is determined by the skills of the two players selected, while their post-match ratings are determined by the game outcome and their respective pre-match ratings, see Fig.~\ref{fig:fig2}(a). We next describe how we determine game outcomes from player accuracies and subsequently update their ratings.

\emph{Outcome determination:} We assume that game outcomes are probabilistic, with the outcome probabilities determined by the accuracies of the two players. To formulate these probabilities, we treat playing accuracy, which is the probability of making an optimal move during a game in our model, as a skill. Thus, a player with the highest accuracy (1) makes optimal moves throughout the game, whereas a player with the lowest accuracy (0) consistently deviates from optimal play. A player with an intermediate accuracy of 0.5, for instance, has an equal probability of making an optimal or non-optimal move throughout the game. This probabilistic interpretation provides a convenient representation of player skill and allows us to express the probabilities of winning, losing, and drawing as functions of the respective accuracies of the two opponents.

Empirical observations suggest that games between highly accurate players often end in draws \cite{glickman_2026,zhou2018draws}, whereas games between players with substantially different accuracies tend to favour the more accurate player \cite{chacoma2025emergent}. Our model for determining game outcomes is designed to qualitatively capture these features.

We now formulate the outcome probabilities in terms of the playing accuracies of the two players. Consider a game between Alice and Bob, with playing accuracies \(a\) and \(b\), and ratings \(r_A\) and \(r_B\), respectively. We define the probabilities of Alice winning (\(p_w\)), losing (\(p_l\)), or drawing (\(p_d\)) the game as
\begin{subequations}
\begin{align}
p_w(a,b) &= a(1-b)\,,\\
p_l(a,b) &= (1-a)b\,,\\
p_d(a,b) &= ab+(1-a)(1-b)\,.
\end{align}
\label{eq:probability}
\end{subequations}
Alice wins with probability \(p_w=a(1-b)\), corresponding to the case in which she makes the best moves while Bob does not. Conversely, Alice loses with probability \(p_l=(1-a)b\), when she fails to make the best moves while Bob does. A draw occurs when both players either make the best moves or fail to do so, giving \(p_d=ab+(1-a)(1-b)\). These probabilities satisfy \(p_w+p_l+p_d=1\), and the outcome of each game is sampled accordingly. 

We denote the outcome of a game from Alice's perspective by \(S_A\), which takes the value \(1\) if Alice wins (Bob loses), \(0.5\) if the game ends in a draw, and \(0\) if Alice loses (Bob wins). The outcome of a game is probabilistic and is characterized by the following distribution:
\begin{align}
S_A=
\begin{cases}
0\,, & {\rm with~probability~} p_l\,,\\
0.5\,, & {\rm with~probability~} p_d\,,\\
1\,, & {\rm with~probability~} p_w\,.
\end{cases}
\label{eq:outcome}
\end{align}

\emph{Rating update:} Once a game completes, we update the ratings of both players based on their relative ratings and the outcome of the game according to the Elo rating system \cite{elo1978rating}. The updated rating of Alice is given by
\begin{align}
r_A^{\rm new}=r_A+K[S_A-f_A(r_A,r_B)]\,,
\label{eq:ratingupdate}
\end{align}
where \(K\) is the growth coefficient and \(f_A(r_A,r_B)\) is the expectation function. Bob's rating changes by the same magnitude but with the opposite sign, such that $r_A^{\rm new}+r_B^{\rm new}=r_A+r_B$. Consequently, the sum of the ratings of all players remains constant throughout the evolution. Since all players start with zero ratings, this reflects the zero-sum nature of the rating update rule \cite{vonNeumann1944}.

The expectation function in Eq.~\ref{eq:ratingupdate}, which is central to the Elo rating scheme \cite{elo1978rating}, is defined as
\begin{align}
f_A(r_A,r_B)=\frac{1}{1+10^{-\frac{r_A-r_B}{\sigma}}}\,,
\label{eq:eqexpectation}
\end{align}
where \(\sigma\) is a scaling constant. The expectation function can be interpreted as the expected score of Alice in a game against Bob \cite{elo1978rating,Jordi2023}. It takes values between 0 and 1, depending on the relative ratings of the two players. When Alice has a much higher rating than Bob, the expectation function is close to 1, indicating that Alice is expected to win ($S_A=1$). Conversely, when Alice has a lower rating than Bob, it is close to 0, indicating that Alice is expected to lose ($S_A=0$). In the rating update Eq.~\ref{eq:ratingupdate}, the difference in the outcome ($S_A$) and the expectation function $f_A(r_A,r_B)$ together determine the change in the rating. Therefore, Alice's rating increases when \(S_A=1\) and decreases when \(S_A=0\) (loss), irrespective of Bob's rating. 

In classical chess, the scaling constant is fixed at \(\sigma=400\), whereas the growth coefficient \(K\) takes one of three values: 10, 20, or 40, depending on the player's rating, age, and experience. A larger value of \(K\) results in faster rating adjustments and, consequently, faster convergence towards the saturation rating. Particularly, $K = 40$ for new players until 30 games and for under-18 players below 2300; $K = 20$ below 2400; $K = 10$ once 2400 is reached. In this study, we use \(\sigma=400\) and \(K=10\) throughout our analysis. 

We now outline the main results. Under random pairing, each player participates in an average fraction of $2/N$ of the total games. The evolution of a player's rating is stochastic due to random pairings with players of varying accuracy and the probabilistic outcomes of games. By averaging over these variations, we compute the evolution of the average rating $r$ of a player with accuracy $a$, as a function of the number of games per player $g$, defined as the total number of games played divided by the number of players. Because two players are involved in a game, the average number of games played by each player, on average, is $2g$. When the number of players is large $(N\to \infty)$, the evolution of the average rating is given by 
\begin{align}
\frac{dr}{dg}\approx 2K\,[\, S(a) -  f(r)\,]\,\,,
\label{eq:ratingupdate2}
\end{align}
See the Appendix for the detailed derivation. The average outcome of a game for a player with accuracy $a$ against the rest of the players $S(a)$ is given by
\begin{equation}
S(a)=\frac{2a+1}{4}\,.
\label{average-outcome}
\end{equation}
Similarly, an approximate expectation function of the player with rating $r$, averaged over all the opponents, is given by
\begin{equation}
f(r)=\frac{1}{2 h(g)} \ln \left(\frac{e^{\,h(g)}+10^{-r/\sigma } }{e^{- h(g)}+10^{- r /\sigma } }\right)
\label{average-expectation}
\end{equation}
where $h(g)=1-10^{-Kg/2\sigma}$. 

 We could not determine the mathematical form for the rating as a function of $g$. Therefore, we integrate Eq.~\ref{eq:ratingupdate2} numerically and compute the rating evolution for players of different accuracies; see Fig.~\ref{fig:fig2}(c) for the results. The rating grows with the number of games for a skilled player $(a>0.5)$, and it decreases for a poorly skilled $(a<0.5)$ player. In either case, the rating saturates beyond a certain number of games, see Fig.~\ref{fig:fig2}(c). The saturation rating can be computed explicitly by setting $ \frac{\partial r}{\partial g}=0$ in Eq.~\ref{eq:ratingupdate2}. Thus obtained saturation rating is,
\begin{align}
r_s = \frac{\sigma}{\ln 10} \left[\ln \left(\frac{1-e^{\frac{2a+1}{2}}}{e^{\frac{2a+1}{2}-2}-1}\right)-1\right]
\label{eq:eq7}
\end{align}
The saturation rating is proportional to the scaling constant \(\sigma\) but is independent of the growth coefficient \(K\). It increases monotonically with accuracy, as shown in Fig.~\ref{fig:fig2}(d). It is positive for \(a>0.5\), zero for $a=0.5$ and negative for \(a<0.5\). Thus, a higher saturation rating corresponds to greater accuracy. 

Interestingly, our analysis reveals that the saturation rating of a player with \(100\%\) accuracy is approximately \(210\) (see Fig.~\ref{fig:fig2}(c) and (d)). This value is substantially lower than the ratings of top-rated classical chess players, which typically approach \(2800\) (see Fig.~\ref{fig:fig1}). The rating evolution described by Eq.~\ref{eq:ratingupdate2} suggests that neither the number of players nor the growth coefficient can account for the discrepancy. Although the initial ratings could account for it to some extent, particularly because new players enter the FIDE list with an average initial rating of around 1400, assigning a nonzero initial rating of 1400 merely shifts all players' ratings by the same amount (see SI, Fig.~S2), without bringing the maximum rating close to that of top-rated real-world players. Similarly, considering different non-uniform accuracy distributions over the same range, \([0,1]\),
raises the rating of the player with $a=1$ only when the mean accuracy is extremely small, which gives unrealistic draw probabilities, see SI, Section S2.2 and Fig.~S3. Therefore, to address this discrepancy, we next introduce strategic opponent selection as a mechanism that allows the high ratings of top chess players without giving unrealistic draw probabilities.

\begin{figure}
\centering
\includegraphics[width=0.75\linewidth]{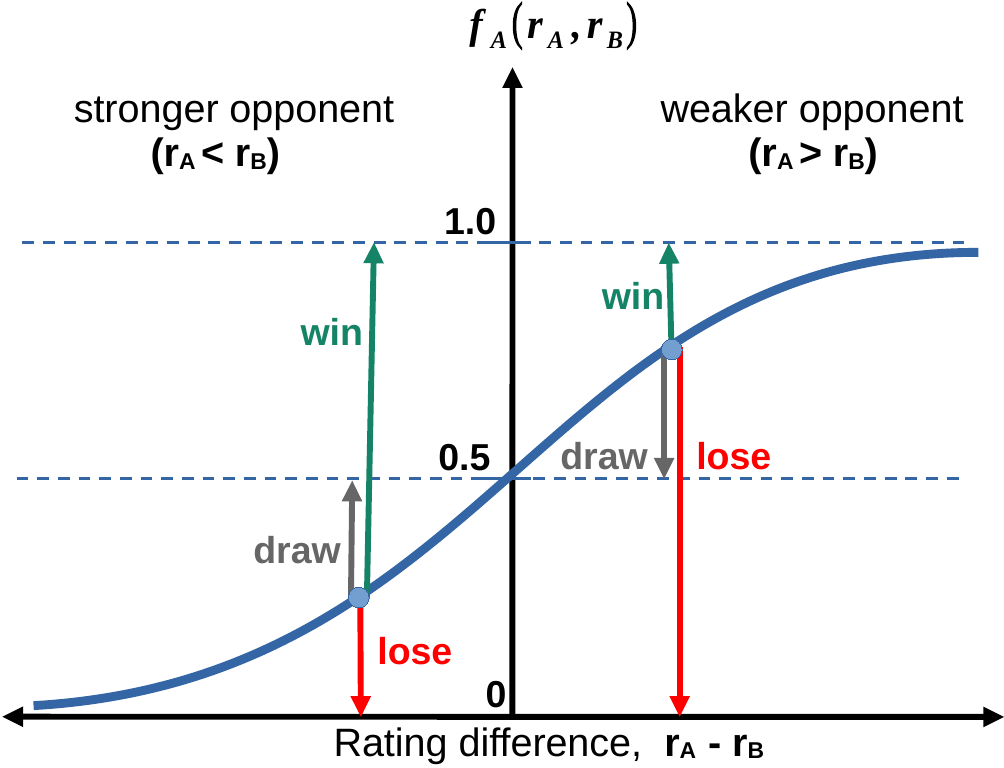}
\caption{Rating gain in a game depends on the relative rating of two players: After a game with Bob, the rating change of Alice is proportional to \(S_A-f_A(r_A,r_B)\), and the change depends on the relative ratings of the players, see Eq.~\ref{eq:ratingupdate}. Even a draw can result in a rating loss to Alice when Bob is lower-rated (i.e., weaker), while a defeat can lead to a substantially larger loss.  The corresponding changes are illustrated as arrows for the different game outcomes.}
    \label{fig:expectation}
\end{figure}

\section{Rating dynamics under strategic pairing}

So far, our model assumes random pairing of players; in practice, opponents are often selected by tournament organizers or by the players themselves based on their ratings \cite{FIDEHandbook,Zak2019,HallLiu2024}. Consequently, top-rated players generally compete against opponents with similar ratings. Such pairings can serve the interests of both tournament organizers and players. While organizers may favor matchups between highly rated players to attract spectators, players may prefer opponents with similar ratings to avoid substantial rating losses from unexpected defeats against lower-rated opponents. Specifically, when playing against a weaker opponent, even a draw can result in a rating reduction, while a loss can lead to a substantial rating penalty, as shown in Fig.~\ref{fig:expectation}. Thus, choosing opponents with similar ratings can help players minimize potential rating losses. Conversely, playing against stronger opponents can offer opportunities for rating gains: a loss results in only a modest rating reduction, a draw can increase the rating, and a win can yield a substantial rating gain (Fig.~\ref{fig:expectation}). 

To study the effect of pairing between players of similar ratings, we modify the random-pairing assumption introduced earlier and assume that each player plays only with the \(x\%\) of other players whose ratings are closest to their own. We refer to this as the \emph{strategic pairing} model.

\begin{figure*}
\centering
\includegraphics[width=0.9\linewidth]{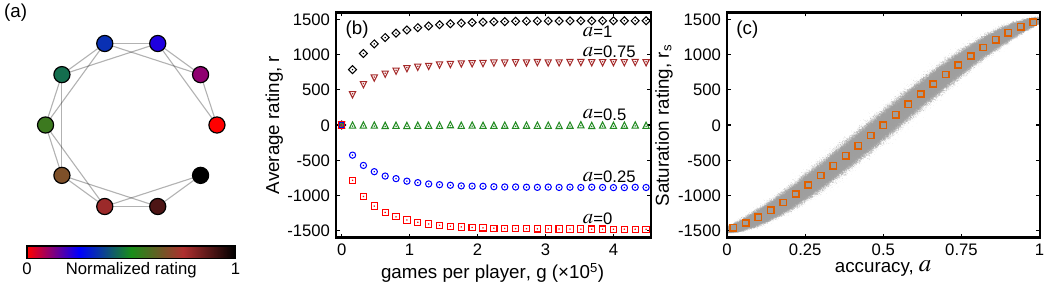}
    \caption{Schematics and results for strategic pairing: (a) Schematic illustration of strategic pairing among players. Each node represents a player, the edges represent mutually accepted games between pairs of players, and the node colors indicate the current ratings of the players, normalized by the highest rating. (b) Evolution of the average rating of strategic players with different accuracies. (c) Saturation rating of strategic players as a function of accuracy \(a\). The gray cloud represents saturation ratings obtained from individual simulations, while the orange squares represent averages over bins of width 0.04. In these simulations, each player chooses to play against only the 3\% of players with the closest ratings. The total number of players is 1000. The results in (b) are averaged over 1000 independent simulation runs. }
    \label{fig:schm1}
\end{figure*}

To implement the strategic pairing, we construct an ordered list of players based on their current ratings. We then select a player at random and choose an opponent randomly from the \(x\%\) of players with ratings closest to the player. However, the pairing is accepted only if the player also belongs to the \(x\%\) of players with ratings closest to the opponent. Otherwise, the opponent is replaced by another candidate, and the selection process is repeated. Thus, a game takes place only when the two players mutually satisfy the nearest-rated-player criterion. Figure~\ref{fig:schm1}(a) illustrates how strategic pairing restricts each player to a subset of the population as potential opponents. Using this scheme, we perform computer simulations to investigate the evolution of player ratings. 

As a consistency check, we first consider sufficiently large values of \(x\), for which the opponent-selection window encompasses nearly the entire rating range of the population. In this limit, our simulations reproduce the results of the random-pairing model. We then progressively decrease \(x\) to investigate the effects of strategic pairing. As \(x\) decreases, the saturation ratings of highly skilled players increase, owing to reduced rating losses from draws and defeats against lower-rated opponents (see SI, Fig.~S4 for the dependence of saturation rating on \(x\)). Figures~\ref{fig:schm1}(b) and (c) show the rating evolution and saturation ratings, respectively, of players with different accuracies, and opponents are selected from the \(3\%\) of players with the closest ratings. As in random pairing, the rating under strategic pairing increases with the number of games for \(a>0.5\), whereas it decreases for \(a<0.5\), eventually reaching saturation, see Figure~\ref{fig:schm1} (b). The saturation rating, \(r_s\), increases with accuracy, ranging from approximately \(-1500\) for the least accurate player (\(a=0\)) to approximately \(1500\) for the most accurate player (\(a=1\)), as shown in Fig.~\ref{fig:schm1}(b) and (c). Thus, under strategic pairing, higher playing accuracy translates into a higher rating. Importantly, when the average initial rating of approximately 1400 is taken into account, the saturation rating of the most accurate player would become comparable to those of top-rated chess players. Further tuning of \(x\) can increase the saturation rating even more. 

We note from Fig.~\ref{fig:schm1}(b) that a typical player in the strategic pairing model requires \(\mathcal{O}(10^5)\) games to reach saturation, substantially more than the \(\mathcal{O}(10^3)\) games played by a real-world chess player. This discrepancy possibly stems from our assumption that all players start with an initial rating of zero. In real-world chess, new players compete against established players whose ratings have already evolved. As illustrated in Fig.~S5, in the model a newcomer playing exclusively against already-saturated players reaches saturation much faster, in \(\mathcal{O}(10^3)\) games, which is comparable to the real-world scenario. Furthermore, FIDE employs higher rating growth coefficients  ($K$) than those considered here for players under 18 and for new players during their first 30 games, potentially accelerating their initial rating growth and convergence to saturation. A more systematic investigation of these effects, which could provide a more realistic description of rating evolution in real-world chess, is beyond the scope of the present study.

\section{Ramifications of personalized strategic pairing}

Although the saturation rating obtained from the strategic pairing is comparable to the ratings observed in real-world chess competitions, the assumption that every player plays only with the \(x\%\) of other players having ratings closest to their own is highly idealized. Real-world chess players have a choice not to play certain tournaments; the number of opponents and hence $x$ is not necessarily the same for all players.  Here we discuss how such individualized or unregulated strategic pairing can influence the accuracy-rating relationship.

Because the rating gains depend crucially on the choice of $x$, when individualized, the strategic pairing may lead to non-uniform rating gains across the population. In particular, a relatively low-skilled player may choose a smaller value of $x$, thereby attaining higher gains and a higher saturation rating. Conversely, a highly skilled player may choose a larger value of $x$, resulting in lower gains and a comparatively modest saturation rating. In this way, unregulated strategic pairing can undermine the ability of ratings to reliably distinguish players of different intrinsic skills. We demonstrate this using specific cases here.

\begin{figure*}
    \centering    \includegraphics[width=0.9\textwidth]{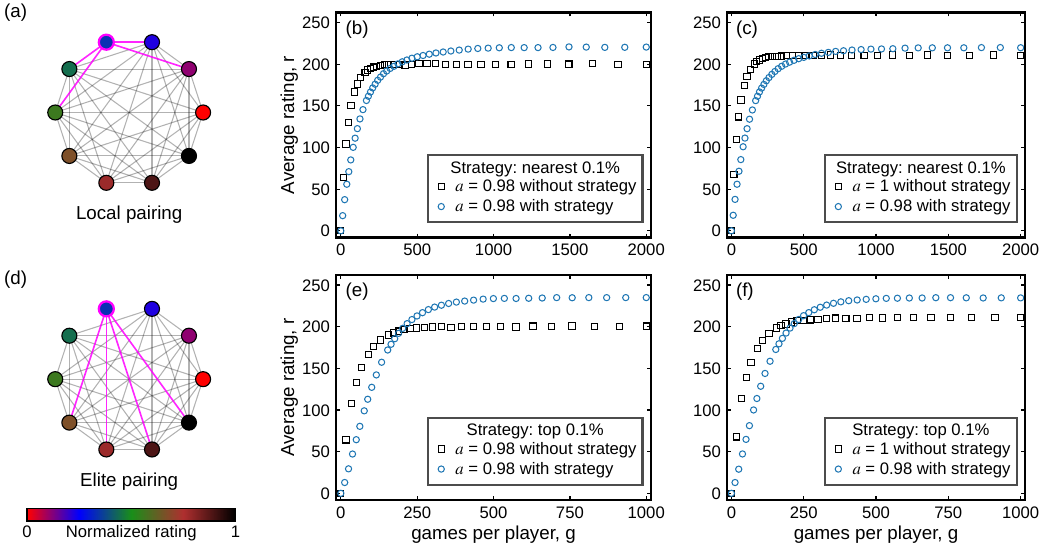}
    \caption{Schematics and results for Local and Elite pairing: (a) and (d) are schematic illustrations of a single player following Local Pairing and Elite Pairing, respectively. Each node represents a player, and each edge represents a mutually accepted game between two players. The node colors indicate the current ratings of the players, normalized by the highest rating. The magenta nodes and edges highlight the strategic player and their games, respectively. (b) The saturation rating of a strategic player with accuracy $0.98$ following Local Pairing is higher than that of a player with the same accuracy who selects opponents randomly. (c) The saturation rating of a strategic player with accuracy $0.98$ following Local Pairing is higher than that of a player with accuracy $1$ who selects opponents randomly. The results in (e) and (f) are analogous to those in (b) and (c), respectively, but for Elite Pairing.}
    \label{fig:fig5}
\end{figure*}

Let us consider a specialized situation in which, except for one strategic player, the rest of the players participate in random pairing. The strategic player can participate in two types of opponent selection:
 (a) \emph{Local pairing}, in which the strategic player chooses \(x\%\) of the total players closest to their own rating as the opponents; (b) \emph{Elite pairing}, in which the strategic player chooses the top-most rated \(x\%\) of the total players as opponents. The difference between Local Pairing and Elite Pairing is illustrated schematically in Figs. \ref{fig:fig5}(a) and (d), respectively. Both represent cases of unregulated strategic pairing, in which one player is free to choose their opponents, while the remaining players do not employ any specific pairing strategy. With these settings, we carry out computer simulations and study the rating evolution of players.

We find that a strategic player with certain accuracy \(a\), following either the Local or Elite Pairing strategy, achieves a higher saturation rating than a player with the same accuracy who selects opponents randomly, as shown in Fig.~\ref{fig:fig5}(b) and (e). More strikingly, the strategic player with a lower accuracy also attains a higher saturation rating than a player with perfect accuracy (\(a=1\)) who selects opponents randomly, as shown in Fig.~\ref{fig:fig5}(c) and (f). Furthermore, the saturation rating under Elite Pairing is higher than that under Local Pairing, indicating that selecting higher-rated opponents can yield larger rating gains and, consequently, a higher saturation rating.

These examples demonstrate that unregulated strategic opponent selection can undermine the reliability of ratings as measures of intrinsic skill. Rather than reflecting skill alone, ratings can be strongly influenced by the strategies players adopt to enhance them. This highlights the need for regulating opponent selection to ensure that ratings remain reliable indicators of player skill.

\section*{Discussion and Conclusions}
Establishing a strong relationship between skill and rating in competitive games is essential for identifying the most skilled players and making reliable predictions of match outcomes. In this context, under what circumstances the performance-based rating system ceases to measure the underlying skill plays an important role. Opponent selection, in which players strategically choose whom to compete against, can influence this relationship and potentially compromise the identification of the better-skilled players. Motivated by these considerations, we investigated how opponent selection influences player ratings in chess.

By treating accuracy as a skill of chess players,  we developed a model that incorporates skill-dependent game outcomes and the Elo method for rating updates. We showed that, under random pairing of players, the rating of a player increases monotonically with a player's accuracy. However, even the most skilled player attains a saturation rating that is an order of magnitude lower than the ratings of top-level real-world chess players. By introducing a strategic pairing in which players compete against opponents with similar ratings, we are able to reproduce real-world chess ratings. Recognizing that players have freedom in choosing their opponents, we further investigate the effects of individualized strategic pairing under different circumstances. We find that a player can attain a higher saturation rating simply by strategically selecting opponents, without any improvement in intrinsic skill. Remarkably, we show through idealized cases that a player with lower accuracy can achieve a higher rating than a more accurate player who follows random pairing. These findings highlight how opponent selection can influence ratings and underscore the need for appropriate regulations governing players' choice of opponents. Overall, our study highlights the important role of opponent selection in shaping rating evolution and demonstrates that competitive ratings reflect not only player skill but also the structure of competition.

Opponent selection is not unique to chess; competitors in other sports, such as boxing \cite{Zafer2023} and tennis \cite{HallLiu2024}, also exercise choice in selecting their opponents. However, quantifying player skill in a manner suitable for predictive modelling can be challenging in these sports. In chess, playing accuracy provides a convenient measure of skill, which we interpret probabilistically as the likelihood of playing an optimal game. This simplified representation of skill makes it possible to investigate the effect of strategic opponent selection on rating evolution.

In real games, a player's intrinsic skill is not known beforehand and may evolve with experience. Our model assumes fixed accuracy and does not account for skill improvement over time, providing an interesting direction for future work. Another possibility is to investigate matchmaking systems that combine random and strategic pairing, allowing players to initially face a wider range of opponents to establish their ratings, followed by predominantly local pairing to ensure more competitive matches. We hope this study stimulates further research into these and related questions concerning the interplay between player skill, opponent selection, and rating evolution.

\section*{Acknowledgements}
The authors acknowledge the use of ChatGPT (GPT-6, OpenAI) for assistance with language editing and improving the readability of the manuscript. Claude (Anthropic; Claude Opus 5.5) was used to help write FIDE rating data scraping and processing code (Figs. 1 and S1). It also helped optimize and modify the simulation codes (verified to reproduce the same results as the originals) and prepare plotting code. All data plots are made directly from the simulation outputs or FIDE records. The authors take full responsibility for the content of the manuscript.

\section*{Author contributions statement}

DB and SS conceptualized the problem, performed the analysis, and wrote the manuscript. SC contributed to the analysis during the initial stage of the work. VB assisted in conceptualizing the problem.

\bibliographystyle{unsrt}
\bibliography{ref}

\begin{appendices}
\section{Appendix A: Derivation of rating evolution under random pairing}

 Here we explain how to compute the average outcome $S(a)$ and the average expectation function $f(r)$ given in Eq.~\ref{average-outcome} and Eq.~\ref{average-expectation}, respectively. To that end, consider the set of accuracies \(\{a_1,a_2,\ldots,a_N\}\) and ratings \(\{r_1,r_2,\ldots,r_N\}\) of \(N\) players. Let the Nth player in the list be a test player having rating $r=r_N$ and accuracy $a=a_N$. We now compute $S(a)$ and $f(r)$ for the test player.

Computation of the average outcome, $$S(a)=\frac{1}{N-1}\sum^{N-1}_{i=1}\overline{S_A(a,a_i)},$$ involves two kinds of averaging: (i) averaging over several games between the test player and the $i$th player (opponent) having accuracy $a_i$, that is $\overline{S_A}$, and (ii) the average over $N-1$ opponents. Using Eq~\ref{eq:outcome} and Eq.~\ref{eq:probability}, the average outcome of games played by the test player against the $i$th player (opponent) having accuracy $a_i$, is
\begin{align}
   \overline{S_A}= p_w(a,a_i) + \frac{1}{2}p_d(a,a_i)\,,
    \label{eq:expectation}
\end{align} 
where $p_w(a,a_i)$ and $p_d(a,a_i)$ are probabilities for the test player to win and draw against the ith player, respectively. Now, the average over different opponents gives the average outcome
\begin{align}
    S(a) =\frac{1}{N-1}\sum^{N-1}_{i=1} \left[p_w(a,a_i) + \frac{1}{2}p_d(a,a_i)\right] 
    \label{eq:expectation2}
\end{align}
Substituting the expressions for $p_w$ and $p_d$ from Eq.~\ref{eq:probability}, and noting that $\frac{1}{N-1}\sum^{N-1}_{i=1}a_i=\frac{1}{2}$ in the large $N$ limit, we get the average outcome given in Eq.~\ref{average-outcome}. 
Let us now look at the average of the expectation function over all $N-1$  opponents:
\begin{align}
f(r)=\frac{1}{N-1}\sum^{N-1}_{i=1} \overline{f_A(r,r_i)}
\label{eq:averageexpectation}
\end{align}
Once again, this too involves two kinds of averages:  (i) averaging over several games between the test player and the $i$th player, that is $\overline{f_A(r,r_i)}$, and (ii) the average over $N-1$ opponents. 

\emph{First-order approximation:} The expectation function [Eq.~\ref{eq:eqexpectation}] is nonlinear, and computing the average expectation function in Eq.~\ref{eq:averageexpectation} is intractable without linearizing it.  Therefore, we approximate the expectation function as follows 
\begin{align}
f_A(r,r_i) \approx \frac{1}{2} + (r-r_i)\frac{\ln 10}{4\sigma}.
\label{eq:firstorderapproximation}
\end{align}
We would like to substitute this form into Eq.~\ref{eq:averageexpectation} and carry out the summation. The sum of ratings of all the players must add up to zero, and therefore, $\sum^{N-1}_{i}r_i=-r$ is finite. For this reason, in the large $N$ limit,  $\frac{1}{N-1}\sum^{N-1}_{i}r_i$ is negligible. Using these arguments in Eq.~\ref{eq:averageexpectation}, we arrive at a first-order approximate form for the average of the expectation function
\begin{align}
f(r)\approx \frac{1}{2} + r\,\frac{\ln 10}{4\sigma}
\label{eq:averageexpectation2}
\end{align}
Substituting Eqs.~\ref{eq:averageexpectation2} and Eq.~\ref{average-outcome} in Eq.~\ref{eq:ratingupdate2}, we obtain, 
\begin{equation}
 \frac{d r}{d g}
\approx \frac{K}{2} \left( 2a-1 -  \frac{\ln 10}{ \sigma} r\right)\,.
\end{equation}
Setting the initial rating of players to zero, we find the rating evolution of players,
\begin{align}
r(a,g) = \sigma \,\frac{2a-1}{ \ln 10} h(g)\,, \qquad h(g)=1-10^{-\alpha g}\,,
  \label{average-rating-growth-meanfield}
\end{align}
where $\alpha=K/2\sigma$ characterizes how fast the rating reaches saturation, $r(a,g\to\infty)=\sigma \,\frac{2a-1}{\ln 10}\,$. 

\begin{figure}
\centering
\includegraphics[width=0.90\linewidth]{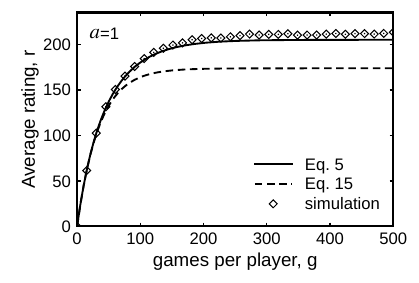}
\caption{Comparison of first-order approximation results in Eq.~\ref{average-rating-growth-meanfield} (dashed line) and Eq.~\ref{eq:ratingupdate2} (solid line) with the simulation results (symbol). Eq.~\ref{eq:ratingupdate2} matches better than the first-order approximation.}
\label{fig:figapproximate}
\end{figure}

Equation \ref{average-rating-growth-meanfield} qualitatively captures the growth of the ratings but does not match the simulation results due to the approximations made in the expectation function in Eq.~\ref{eq:firstorderapproximation}, see Fig.~\ref{fig:figapproximate}.

\emph{Improved approximation:} The relationship derived between rating and accuracy of a player in Eq.~\ref{average-rating-growth-meanfield} can be used to improve the relationship. To this end, in Eq.~\ref{eq:averageexpectation}, we rewrite the rating of the opponent $r_i$ in terms of the accuracy of the opponent $a_i$ using Eq.~\ref{average-rating-growth-meanfield}. Then the averaging is carried out over all possible values of accuracies. Thus, 
\begin{align}
f(r)=\frac{1}{N-1}\sum^{N-1}_{i=1} \overline{f_A(r,r_i)} \approx \int_0^{1}f_A[r,r'(a',g)]da'\,,
\label{eq:averageexpectation3}
\end{align}
where $r'(a',g)$ is the rating of the opponent with accuracy $a'$. Substituting the form of $r'(a',g)$ provided in Eq~\ref{average-rating-growth-meanfield} in the explicit form of the expectation function $f_A[r,r'(a',g)]$ and integrating it with respect to $a'$, we obtain Eq~\ref{average-expectation}. Figure~\ref{fig:figapproximate} demonstrates how the first-order approximation in Eq.~\ref{average-rating-growth-meanfield} and Eq.~\ref{eq:ratingupdate2} compares with the simulations.

\end{appendices}

\end{document}